\documentclass[11pt]{article}
\usepackage[T1]{fontenc}
\usepackage[margin=1in]{geometry}
\usepackage{amsmath,amssymb,amsthm,bm}
\usepackage{graphicx,booktabs,longtable,array}
\usepackage{placeins}
\usepackage{xcolor}
\usepackage[natbibapa]{apacite}
\usepackage[colorlinks=true,linkcolor=blue!50!black,citecolor=blue!50!black,urlcolor=blue!50!black]{hyperref}
\makeatletter
\AtBeginDocument{\csname NAT@longnamesfalse\endcsname}
\makeatother
\newcommand{\m}{\bm{m}}
\newcommand{\dd}{\bm{d}}
\newcommand{\btheta}{\bm{\theta}}
\newcommand{\D}{\mathcal{D}}
\newcommand{\E}{\mathbb{E}}
\newcommand{\Var}{\operatorname{var}}

\title{On the Meaning of Uncertainty in Machine-Learning-Based Full-Waveform Inversion}
\author{%
Sihong Wu\textsuperscript{1}\quad
Mauricio Araya-Polo\textsuperscript{2}\quad
Laurent Demanet\textsuperscript{1,3}\quad
Aim\'e Fournier\textsuperscript{1}\\[0.7em]
\small\textsuperscript{1}Earth Resources Laboratory, Department of Earth, Atmospheric, and Planetary Sciences,\\
\small Massachusetts Institute of Technology, Cambridge, MA 02139, USA\\[0.3em]
\small\textsuperscript{2}TotalEnergies EP Research \& Technology USA, Houston, TX 77002, USA\\[0.3em]
\small\textsuperscript{3}Department of Mathematics, Massachusetts Institute of Technology,\\
\small Cambridge, MA 02139, USA}
\date{}

\begin{document}

\maketitle

\begin{abstract}
Uncertainty in full-waveform inversion (FWI) arises from multiple sources and
affects decisions in subsurface energy and environmental applications. Advances
in machine learning (ML) have enabled flexible approaches to uncertainty
quantification (UQ) with rapid prediction. However, how different ML methods
represent uncertainty sources in FWI remains insufficiently understood,
limiting meaningful comparison and the use of their estimates in subsurface
interpretation. This study investigates Monte Carlo (MC) dropout, deep ensembles,
a conditional normalizing flow (cNF), and a cNF ensemble in learned
two-dimensional acoustic FWI. The methods achieved similar reconstruction accuracy, comparable to multi-scale FWI. The analysis distinguishes epistemic uncertainty
about the learned inverse relation from aleatoric variability associated with
observation noise and inversion non-uniqueness. For point-estimate networks,
MC dropout and deep ensembles provide epistemic proxies through predictor
disagreement. A single cNF estimates conditional aleatoric variability, whereas
a cNF ensemble represents both kinds of uncertainty. These interpretations are further
supported by controlled experiments in which increasing training-set size
reduced the epistemic proxies, while stronger observation noise increased
the cNF aleatoric estimates. The resulting uncertainty magnitudes are therefore
not interchangeable across methods and should be interpreted in light of
the uncertainty terms represented by each method. By partitioning
predictive uncertainty into aleatoric and epistemic terms, this study
provides a framework for understanding the capabilities and limitations of
different ML-based UQ methods. It offers a basis for choosing methods suited
to the uncertainty sources of interest, and interpreting the reliability of
reconstructed subsurface features.
\end{abstract}


\section{Introduction}\label{sec:introduction}

Full-waveform inversion (FWI) reconstructs subsurface velocity structure from seismic
observations \citep{virieux2009overview}. Promising applications of seismic methods
include resource exploration, environmental investigation and reservoir
characterization, such as geothermal exploration
\citep{julian1996geothermal,tognarelli2020velocity}, natural hydrogen exploration
\citep{chevrot2025hydrogen}, and time-lapse monitoring of geological CO$_2$ storage
\citep{arts2004monitoring}.
Deterministic inversion typically yields a single preferred velocity model.
However, FWI suffers from non-uniqueness in practice because of limited acquisition
coverage and bandwidth, parameter trade-offs, and uncertainties in observations and
simulated wavefields \citep{tarantola1986strategy,virieux2009overview}.
Multiple velocity models can therefore explain the observations within these
uncertainties, a range of possibilities that a single reconstruction cannot convey.
Uncertainty quantification helps assess how well subsurface features are constrained
by the data and how alternative reconstructions may affect subsequent decisions.

Bayesian inversion provides a probabilistic framework for uncertainty quantification
(UQ) in seismic inverse problems. It combines prior information about subsurface
structure with a likelihood that relates observed and simulated waveforms through a
probabilistic description of data errors \citep{tarantola1982quest}. The resulting
posterior distribution describes the relative plausibility of alternative velocity
models. Markov chain Monte Carlo methods explore this
distribution by generating samples, using algorithms such as Metropolis-type sampling
\citep{mosegaard1995montecarlo} and Hamiltonian Monte Carlo
\citep{gebraad2020bayesian}. Alternatively, local Gaussian approximations characterize
uncertainty around a maximum a posteriori estimate \citep{buithanh2013computational},
while variational inference approximates the posterior through optimization.
For example, Stein variational gradient descent (SVGD) approximates the posterior
using interacting particles that represent candidate velocity models
\citep{zhang2020variational}. In FWI, high-dimensional velocity models and repeated
wave-equation simulations make these calculations expensive, motivating more
efficient approaches to posterior inference.

Machine learning (ML) has opened new avenues for UQ in FWI. These approaches can be
broadly grouped by how networks are used: as computational surrogates, representations
of geological priors, and predictors of velocity models and their uncertainty.
First, surrogate networks approximate seismic forward calculations
\citep{yang2021seismic}, while some predict the data misfit directly
\citep{khanmohammadi2026surrogate}. Second, generative networks can encode geological priors
in lower-dimensional representations, allowing posterior sampling over fewer unknowns
\citep{mosser2020stochastic}. Third, uncertainty can be estimated from variability
in network predictions or from learned conditional distributions.
Monte Carlo (MC) dropout generates predictions with different
dropout masks, while deep ensembles combine independently trained networks
\citep{gal2016dropout,lakshminarayanan2017simple}. MC dropout applications include
velocity uncertainty estimation in FWI \citep{zhu2022integrating} and CO$_2$
saturation uncertainty estimation in seismic monitoring \citep{um2024realtime}.
\citet{qu2024uncertainty} compared deep ensembles with MC dropout and proposed
importance sampling to correct for differences between the ensemble sampling
distribution and the target posterior over network parameters.
Invertible neural networks (INNs) have also been used to approximate posterior
distributions in acoustic FWI with a one-dimensional velocity profile
\citep{rizzuti2020parameterizing}.
A conditional normalizing flow (cNF) uses invertible transformations to learn flexible conditional
distributions that support efficient sampling and tractable density evaluation
\citep{papamakarios2021normalizing}. In FWI, cNFs can estimate distributions
of velocity models using features extracted from seismic observations through
wave-equation imaging
\citep{yin2024wise}. Across these groups, networks can amortize
the upfront costs of data generation and training over subsequent evaluations,
enabling rapid prediction \citep{yang2021seismic,yin2024wise}.
However, these methods differ in what is randomized
and what is conditioned,
requiring careful interpretation of the reported
uncertainty.

The uncertainty associated with these predictions has two main sources:
aleatoric and epistemic uncertainty
\citep{kendall2017uncertainties,hullermeier2021aleatoric}.
In supervised learning, aleatoric uncertainty concerns variability inherent in the
assumed data-generating and observation processes. In inverse problems, this
includes observation noise and ambiguity between velocity models that produce
indistinguishable observations. This variability persists even when sufficient
training examples are available. More informative observations, such as broader
acquisition coverage or lower noise levels, can reduce it. Epistemic uncertainty
concerns incomplete knowledge of the learned inverse relation, including limitations
associated with finite training data, the network representation, and optimization.
It can decrease with informative training examples or improved network representations
and training procedures. The boundary between the two terms depends on
statistical assumptions and available information \citep{derkiureghian2009aleatory},
and their estimated contributions may be difficult to separate in practice.

To address this interpretive gap, this study investigates the sources of uncertainty captured by different
ML methods for two-dimensional (2D) acoustic velocity inversion. The comparison
includes MC dropout, deep ensembles, a single cNF, and an ensemble of cNFs.
The analysis identifies the statistical quantities estimated by each method and
examines how they reflect aleatoric and epistemic uncertainty. Controlled experiments
assess these interpretations by varying the learning and observation conditions.
These analyses help interpret differences in reported uncertainty in light of
the statistical quantity represented by each method. By combining statistical
analysis with empirical evaluation, the study provides a framework for assessing
the meaning and limitations of uncertainty estimates in ML-based FWI.

\section{Seismic inversion: problem formulation and uncertainty}\label{sec:framework}
\subsection{Seismic inverse problem}\label{sec:inverse-problem}

The seismic inverse problem considered here assumes 2D constant-density
acoustic wave propagation. Let $\m$ denote a discretized subsurface velocity model
and $\dd$ the corresponding observed seismic gathers. For a specified acquisition
geometry and source wavelet, the forward map $\bm F$ predicts the noise-free data
$\dd_0=\bm F(\m)$. It includes waveform simulation and the preprocessing applied before
the gathers enter the networks. The observed seismic data satisfy
\begin{equation}\label{eq:observation-model}
    \dd = \bm F(\m) + \bm\varepsilon,
\end{equation}
where $\bm\varepsilon$ denotes additive observation noise. The inverse problem is
to infer $\m$ from an observation $\dd$.

Bayes' rule gives the conditional
model distribution \citep{tarantola2005inverse},
\begin{equation}\label{eq:target-conditional}
    p(\m\mid\dd)
    = \frac{p(\dd\mid\m)\,p(\m)}{p(\dd)}.
\end{equation}
The \emph{prior} $p(\m)$ represents geological information available before
observing $\dd$. The \emph{likelihood} $p(\dd\mid\m)$ measures how well $\m$ explains the observed data under the assumed observation law, i.e., it is the probability density of the data residual $\dd-\bm F(\m)$ under the assumed observation-noise model. The \emph{evidence} $p(\dd)$ is the marginal probability density of the
observation and normalizes the posterior. The \emph{posterior} $p(\m\mid\dd)$
describes the relative plausibility of velocity models after incorporating the
observation.

Within a supervised learning framework, the inverse relation is learned from a
training dataset
$\D=\{(\dd_n,\m_n)\}_{n=1}^{N}$, where $N=N_{\mathrm{train}}$ counts the data--model
pairs. The network parameters are denoted by $\btheta$, and
$\widehat{\btheta}$ denotes the network parameters after training.
A point-estimate network returns one reconstruction,
$\widehat{\m}=\bm f_{\widehat{\btheta}}(\dd)$, whereas a conditional density network
represents a distribution $p_{\widehat{\btheta}}(\m\mid\dd)$ intended to approximate
the target $p(\m\mid\dd)$ in Eq.\ \eqref{eq:target-conditional}.
For methods that sample a latent vector $\bm z$ during prediction, different draws
of $\bm z$ can produce different velocity samples while
$\dd$ and $\widehat{\btheta}$ remain fixed. Throughout, a
\emph{model} refers to a velocity model and a \emph{network} to its learned inverse
predictor; Appendix~\ref{app:notation} collects the notation.

\subsection{Aleatoric and epistemic uncertainty}\label{sec:uncertainty-components}

Within supervised velocity inversion, aleatoric uncertainty concerns ambiguity in
the velocity model caused by observation noise and non-uniqueness of the seismic
inverse problem. Different velocity models can remain compatible with the available
observations even when the conditional inverse distribution is learned accurately. This uncertainty persists with increasing training-set size, but can be reduced by more informative seismic observations.
Epistemic uncertainty concerns incomplete knowledge of this distribution arising from finite training data, limitations of the network architecture, and imperfect optimization. Additional training data can reduce the finite-sample component, while architectural and optimization limitations may persist even as the training-set size increases.

Some UQ methods use multiple predictors to represent uncertainty about the inverse
relation learned from $\D$. We denote by $q_\D(\btheta)$ the distribution of effective predictors generated by the learning procedure, where $\btheta$ indexes the predictor. For deep ensembles, this distribution assigns equal weights to independently trained network members; for MC dropout, it describes the sampling of dropout masks while the fitted network weights remain fixed. Depending on the learning procedure, $q_\D(\btheta)$ may or may not admit a Bayesian interpretation as a parameter posterior $p(\btheta\mid\D)$ \citep{wilson2025uncertainty}. (Such an interpretation would require that $q_\D(\btheta)$ coincide with the posterior obtained from a specified prior $p(\btheta)$ and likelihood $p(\D\mid\btheta)$, according to Bayes' rule, which is not assumed for the methods considered here.)

Averaging the conditional model distributions gives
the predictive distribution of the method $p(\m\mid\dd,\D)$, namely
\[
\begin{aligned}
p(\m\mid \dd, \D) &= \E_{\btheta\sim q_\D}[p_{\btheta}(\m\mid \dd, \D)]\\
&= \int p_{\btheta}(\m\mid \dd, \D) q_\D(\btheta) \, \mathrm{d}\btheta.
\end{aligned}
\]
If the training dataset $\D$ is itself treated as random,
a further averaging gives the dataset-marginalized predictive
distribution
\[
\begin{aligned}
\bar p(\m\mid\dd)
&= \mathbb E_\D [p(\m\mid\dd,\D)]\\
&= \int\!\!\int
p_{\btheta}(\m\mid\dd,\D)\,
q_\D(\btheta)\,p(\D)\,\mathrm{d}\btheta\,\mathrm{d}\D.
\end{aligned}
\]
Under suitable assumptions on the training-data distribution, network expressiveness, and optimization, a statistically consistent learning procedure yields $\bar p(\m\mid\dd)\to p(\m\mid\dd)$ as the training-set size tends to infinity. At finite training size, however, this agreement is not guaranteed, even after averaging over training datasets.

With finite second
moments, the variance of the represented predictive distribution satisfies the following pixelwise decomposition through the
law of total variance \citep{kendall2017uncertainties}:
\begin{equation}\label{eq:total-variance}
\Var(\m\mid\dd,\D)
= \underbrace{\E_{{\btheta}\sim q_\D}\!\left[\Var(\m\mid\dd,\btheta)\right]}_{\mathcal A(\dd,\D)\;\text{\parbox[t]{.17\textwidth}{(within-predictor,\\aleatoric estimate)}}}
+ \underbrace{\Var_{{\btheta}\sim q_\D}\!\left(\E[\m\mid\dd,\btheta]\right)}_{\mathcal E(\dd,\D)\;\text{\parbox[t]{.18\textwidth}{(between-predictor,\\epistemic proxy)}}}.
\end{equation}
The first term starts with $\Var(\m\mid\dd,\btheta) = \Var_{p_{{\btheta}}(\m\mid\dd,\D)}(\m)$, the variance of velocity
values conditioned on one predictor's %
parameters held
fixed. This variance describes the velocity variability that the predictor assigns
to the observation. Averaging these conditional variances across predictors gives
the within-predictor variance, $\mathcal{A}(\dd,\D)$, used as a conditional aleatoric-uncertainty
estimate. The second term starts with $\E[\m\mid\dd,\btheta]=\E_{p_{{\btheta}}(\m\mid\dd,\D)}[\m]$, the predicted mean velocity conditioned on one network. Its variance across predictors gives the between-predictor
variance, $\mathcal{E}(\dd,\D)$, which measures disagreement between their mean
reconstructions of the same observation. This between-predictor variance is used as an epistemic proxy.
The decomposition is exact for the represented predictive distribution, and an analytical illustration in the case of multinormal distributions is presented in Appendix \ref{app:lotv}. In
practice, however, interpreting $\mathcal{A}(\dd,\D)$ as aleatoric uncertainty depends on
whether the learned distributions capture the velocity variability compatible
with the observations. Interpreting $\mathcal{E}(\dd,\D)$ as epistemic uncertainty
requires the predictors to represent plausible alternatives for the inverse
relation given the available training information. Predictors that share similar
errors may agree closely even when the inverse relation remains poorly learned.

If the training dataset $\D$ is itself treated as random,
a further application of the law of total variance yields
a three-term decomposition of the dataset-marginalized
predictive distribution:
\begin{equation}\label{eq:total-variance-datasets}
\begin{aligned}
\Var(\m\mid\dd)
&= \E_\D[\Var(\m\mid\dd,\D)]
 + \Var_\D(\E[\m\mid\dd,\D])\\
&= \underbrace{
\E_\D[\mathcal A(\dd,\D)]
}_{\text{Aleatoric estimate}}
+ \underbrace{
\E_\D[\mathcal E(\dd,\D)]
}_{\text{Predictor epistemic proxy}}\\
&\quad+
\underbrace{
\Var_\D\left(
\E_{{\btheta}\sim q_\D}
[\E[\m\mid\dd,\btheta]]
\right)
}_{\text{Finite-sample epistemic proxy}}.
\end{aligned}
\end{equation}
The first two terms average the within-predictor and
between-predictor variances of Eq.~\eqref{eq:total-variance}
over training datasets. Note $\Var(\m\mid\dd) = \Var_{\bar p(\m\mid\dd)}(\m)$, and we remind the reader that the predictive distribution $\bar p(\m\mid\dd)$ is not necessarily the true posterior $p(\m\mid\dd)$. The third term measures the
variability of the ensemble-mean prediction across
independently drawn training datasets, capturing an
additional source of epistemic uncertainty associated
with finite training information.

With the observation $\dd$ held fixed, this third term
is, in principle, accessible through bootstrap resampling
of the training data and retraining the predictors,
although it is not estimated in the experiments below.

\section{Methods and experimental design}\label{sec:methods}\label{sec:experiments}
\subsection{Velocity models, seismic simulation, and dataset construction}\label{sec:dataset}

The dataset contains 11{,}000 pairs of 2D P-wave velocity models and synthetic
seismic observations from a GeoFWI3D-derived collection
\citep{swaminadhan2026geofwi3d}. GeoFWI3D provides three-dimensional (3D) velocity
volumes with layered stratigraphy, fault systems, salt bodies, and combined
fault--salt structures. Central vertical slices give $96\times96$ velocity models $\m$,
with velocities approximately between 1500 and 4530~m/s. A grid spacing of 9~m
is assigned in both directions. All ML methods use the same split of 10{,}000
training pairs, 500 validation pairs, and 500 test pairs.

Seismic observations $\dd$ are simulated using the 2D constant-density acoustic wave
equation with CPML absorbing boundaries \citep{komatitsch2007unsplit} on all four sides \citep{meng2020minimodfinitedifferencesolver}.
Forward modeling required approximately 2~s per velocity model on an NVIDIA GH200 GPU,
corresponding to approximately 20{,}000~s (5.6~h) to generate the seismic observations
for the 10{,}000 training models.

\begin{figure}[!htbp]
\centering
\includegraphics[width=0.94\linewidth]{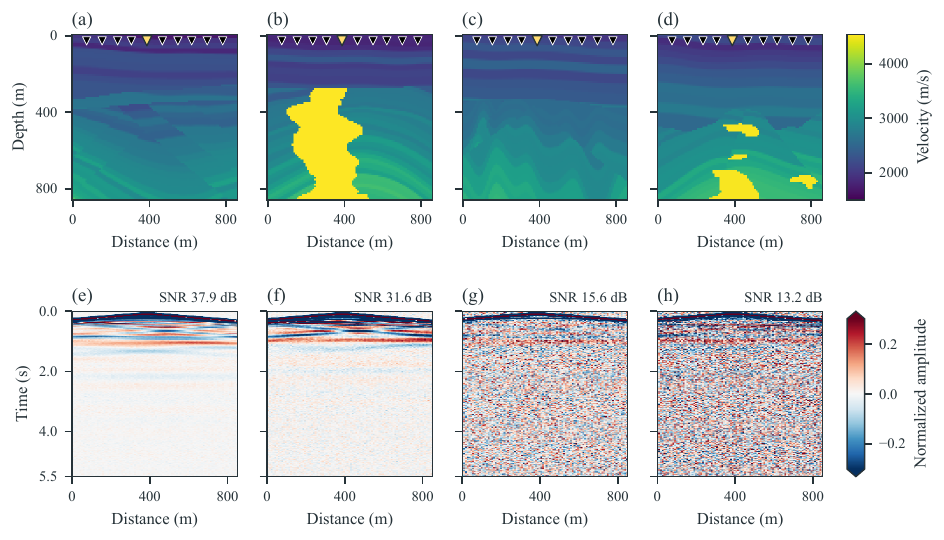}
\caption{\textbf{Velocity model examples.}
(a--d) Four velocity models. All ten sources are marked by
triangles at a depth of 27~m. The fifth source, at a horizontal position
of 387~m, is yellow; the other nine are black.
(e--h) Corresponding shot gathers, aligned with the velocity
models above, after time averaging and normalization by the shared training-data
RMS scale. SNR labels refer to each full ten-shot input. Each panel shows all
250 time samples of the fifth shot, covering approximately 5.5~s.}
\label{fig:data-examples}
\end{figure}

Table~\ref{tab:acquisition} summarizes the acquisition
and sampling settings.
Each seismic trace is averaged over non-overlapping windows of ten saved samples,
reducing its length to 250 samples. Seismic inputs share a root-mean-square (RMS)
normalization scale estimated from training data, preserving relative amplitudes.
Velocity targets are linearly normalized to $[-1,1]$ using the training-set minimum
and maximum. Training inputs remain noise-free with probability 0.2;
otherwise, independent zero-mean Gaussian noise is added with a signal-to-noise
ratio (SNR) drawn uniformly between 10 and 40~dB; that is, for a noise-free input $\dd_0$,
the noise standard deviation is
$\sigma_{\varepsilon}=\|\dd_0\|_{\mathrm{rms}}\,10^{-\mathrm{SNR}/20}$,
where $\dd_0$ is the preprocessed, normalized input and its RMS is computed over
all shots, time samples, and receivers for that velocity model.
During training, the noise condition and realization are sampled
anew each time an example is presented. In the direct method comparison, each
velocity model is paired with one fixed observation shared across ML methods.
Figure~\ref{fig:data-examples} illustrates four velocity models and their
corresponding seismic inputs under the same acquisition geometry.

\begin{table}[htbp]
\centering
\small
\caption{Acquisition and sampling settings for the seismic data used in this study.}
\label{tab:acquisition}
\begin{tabular}{@{}p{0.29\linewidth}p{0.65\linewidth}@{}}
\toprule
Item & Setting\\
\midrule
Sources & 10 shots at 27~m depth\\
Receivers & 94 at 9~m depth; 9~m horizontal spacing\\
Source wavelet & Ricker wavelet with a 15~Hz peak frequency\\
Recorded traces & Approximately 5.5~s; 2500 samples at 2.2~ms intervals\\
Network input & $10\times250\times94$ (shots $\times$ time samples $\times$ receivers)\\
\bottomrule
\end{tabular}
\end{table}

\subsection{ML-based UQ methods}\label{sec:uq-methods}

For each observation $\dd$ and training set $\mathcal D$, we evaluate the predictive distribution in Eq.~(3). We suppress $\mathcal D$ in $\mu(\dd)$, $\mathcal A(\dd)$ and $\mathcal E(\dd)$ when the training set is clear. We write $\widehat\mu(\dd)$ for the estimate of the predictive mean from a finite set of predictions. All moments and squared differences are evaluated pixelwise.

\subsubsection{Monte Carlo dropout}\label{sec:mc-dropout}

The MC dropout network maps a seismic observation to a velocity model.
Dropout remains active during prediction, generating different reconstructions by
randomly masking, i.e., removing network activations \citep{gal2016dropout}. Let $\bm\xi_s$ denote
the collection of binary dropout masks for pass $s$. With the trained parameters
$\widehat{\btheta}$ and observation $\dd$ fixed, each pass returns
$\m^{(s)}=\bm f_{\widehat{\btheta}}(\dd;\bm\xi_s)$.
The same dropout probabilities are used during training and prediction.
For $S$ independently sampled mask configurations, the mean of predictions
and empirical variance are
\begin{equation}\label{eq:mcd-moments}
\begin{aligned}
    \widehat\mu(\dd) &= \frac{1}{S}\sum_{s=1}^{S}\m^{(s)},\\
    \widehat{\mathcal{E}}(\dd) &= \frac{1}{S}\sum_{s=1}^{S}
        \bigl(\m^{(s)}-\widehat\mu(\dd)\bigr)^2.
\end{aligned}
\end{equation}
For a fixed mask, the point-estimate network returns one
velocity model; its variability across passes comes from changing masks.

\subsubsection{Deep ensemble}\label{sec:deep-ensemble}

A deep ensemble combines multiple networks, each trained to predict a velocity
model from seismic observations. The networks are trained separately using
different random initializations and stochastic optimization paths
\citep{lakshminarayanan2017simple}. In the point-estimate ensemble considered here,
the members share an architecture and training dataset. The prediction of member
$k$ for observation $\dd$ is denoted by $\bm f_{\btheta_k}(\dd)$.
Equal weighting gives the mean of predictions and
between-member variance
\begin{equation}\label{eq:de-moments}
\begin{aligned}
    \mu(\dd) &= \frac{1}{K}\sum_{k=1}^{K}\bm f_{\btheta_k}(\dd),\\
    \mathcal{E}(\dd) &= \frac{1}{K}\sum_{k=1}^{K}
        \bigl(\bm f_{\btheta_k}(\dd)-\mu(\dd)\bigr)^2,
\end{aligned}
\end{equation}
where $K$ is the number of members. Once training is complete, each member's
prediction is deterministic for a fixed observation; variability arises from
selecting different members. Evaluating all $K$ members gives the exact moments
of this finite predictive mixture.

\subsubsection{Conditional normalizing flow}\label{sec:conditional-flow}

A cNF represents a conditional velocity distribution through an invertible
mapping between a velocity model $\m$ and a latent vector $\bm z$, conditioned on
the seismic observation $\dd$ \citep{papamakarios2021normalizing}.
Samples are generated in the latent-to-velocity direction as
\begin{equation}\label{eq:cnf-sampling}
    \m=G_{\btheta}(\bm z;\dd),
    \qquad \bm z\sim p_z=\mathcal{N}(\bm 0,\bm I).
\end{equation}
The latent vector has the same dimension as the velocity model. For each fixed
$\dd$, $G_{\btheta}$ and its inverse are differentiable. During training, the
velocity-to-latent mapping $\bm z=G_{\btheta}^{-1}(\m;\dd)$ allows the conditional
density to be evaluated using the standard change-of-variables rule:
\begin{equation}\label{eq:cnf-density}
    p_{\btheta}(\m\mid\dd)
    =p_z\!\left(G_{\btheta}^{-1}(\m;\dd)\right)
    \left|\det\frac{\partial G_{\btheta}^{-1}(\m;\dd)}{\partial\m}\right|.
\end{equation}
The determinant accounts for how the transformation changes volume in velocity
space, with $\dd$ held fixed. The network parameters are fitted by conditional
maximum likelihood; for supervised pairs, the negative log-likelihood objective is
\begin{equation}\label{eq:cnf-nll}
    \mathcal{L}_{\mathrm{NLL}}(\btheta)
    =-\frac{1}{N}\sum_{n=1}^{N}\log p_{\btheta}(\m_n\mid\dd_n).
\end{equation}
The theoretical connection between this training objective and the Bayesian
posterior is derived in Appendix~\ref{app:cnf-bayes}.

After training, repeated latent draws at fixed $\widehat{\btheta}$ and $\dd$
provide samples from $p_{\widehat{\btheta}}(\m\mid\dd)$ and estimates of its
conditional mean $\mu_{\widehat{\btheta}}(\dd)$ and variance
$V_{\widehat{\btheta}}(\dd)$. The transformation is deterministic for a specified
latent vector; i.e., the sampling variability comes from $\bm z$.

\subsubsection{Ensemble of cNFs}\label{sec:flow-ensemble}

An ensemble of cNFs combines $K$ separately trained conditional distributions.
With equal member weights, the predictive mixture is
\begin{equation}\label{eq:cnf-mixture}
    p(\m\mid\dd,\D)=\frac{1}{K}\sum_{k=1}^{K}p_{\btheta_k}(\m\mid\dd).
\end{equation}
A draw from this mixture is obtained by selecting a member uniformly and then
sampling its latent vector. Thus, both the selected network and the latent draw
can vary while the seismic observation remains fixed.

Writing $\mu_k(\dd)=\mu_{\btheta_k}(\dd)$ and
$V_k(\dd)=V_{\btheta_k}(\dd)$ for the member moments, the mixture mean and the
two terms of Equation~\eqref{eq:total-variance} are
\begin{equation}\label{eq:cnf-mixture-moments}
\begin{aligned}
    \mu(\dd) &= \frac{1}{K}\sum_{k=1}^{K}\mu_k(\dd),\\
    \mathcal{A}(\dd) &= \frac{1}{K}\sum_{k=1}^{K}V_k(\dd),\\
    \mathcal{E}(\dd) &= \frac{1}{K}\sum_{k=1}^{K}
        \bigl(\mu_k(\dd)-\mu(\dd)\bigr)^2.
\end{aligned}
\end{equation}
The total mixture variance is $\mathcal{A}(\dd)+\mathcal{E}(\dd)$: the within-predictor
variance plus the between-predictor variance.

The target conditional distribution $p(\m\mid\dd)$ in
Equation~\ref{eq:target-conditional} is defined by the geological prior, forward
map, and observation-noise distribution. The cNF methods are trained to approximate
this distribution through conditional maximum likelihood. For MC dropout and the deep ensemble (DE), each effective predictor returns a single velocity model, so $\mathcal A=0$. For a single fitted cNF, $\mathcal E=0$ and $\mathcal A=V_{\widehat{\boldsymbol\theta}}$. The cNF ensemble represents both terms. These zeros follow from the construction of each method. For example, a single cNF can have $\mathcal E=0$ even when its mean prediction would change substantially if trained on a different sample.

\subsection{Implementation, training, and evaluation}\label{sec:training-protocol}
\subsubsection{Shared network architecture and point-estimate training}\label{sec:shared-network}

\begin{figure}[!htbp]
\centering
\includegraphics[width=\linewidth]{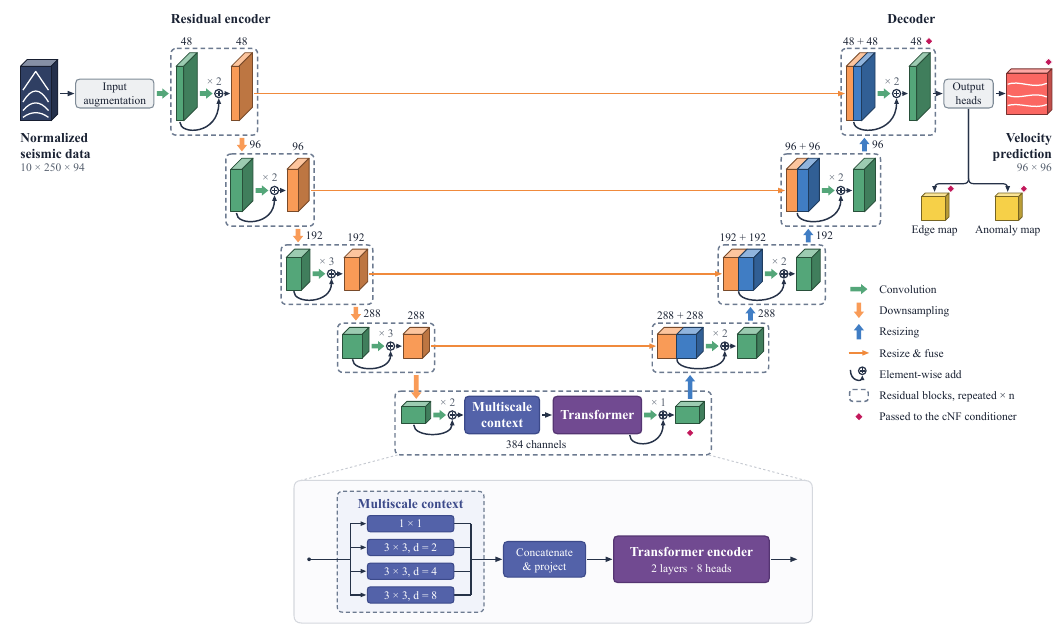}
\caption{\textbf{Shared U-Net backbone architecture.}
The residual encoder extracts features from normalized seismic data, and the
decoder combines resized features through skip connections to predict velocity.
Numbers above feature volumes indicate channel counts; numbers following
$\times$ indicate residual-block counts. The inset expands the multiscale
context module and the two-layer transformer encoder at the bottleneck.
Output heads provide the velocity prediction, edge map, and anomaly map.
Five magenta diamonds identify the tensors supplied to the cNF conditioner:
final decoder features, bottleneck features, velocity prediction, edge map,
and anomaly map.}
\label{fig:backbone}
\end{figure}

All ML methods use the same U-Net-based backbone architecture, with separately trained parameters
(Figure~\ref{fig:backbone}). The backbone maps
the $10\times250\times94$ seismic input to a $96\times96$ velocity prediction.
An encoder extracts features at multiple resolutions, and a decoder combines
them through skip connections \citep{ronneberger2015unet}. Residual convolutional blocks \citep{he2016deep} with group
normalization \citep{wu2018group} are used throughout, while dilated convolutions \citep{yu2016multiscale} and a two-layer
transformer encoder \citep{vaswani2017attention} provide context at the bottleneck. The output combines a
fixed offset derived from the mean training velocity model with learned
corrections and a detail branch; and a hyperbolic tangent bounds the prediction
within the normalized velocity range. Auxiliary outputs represent coarse
velocity models, interfaces between regions of contrasting velocities, and local velocity anomalies. The magenta diamonds
in Figure~\ref{fig:backbone} mark the features and outputs used by the cNF
conditioner.

The point-estimate networks are trained with a composite loss that combines
pixelwise velocity fitting, matching of interfaces and multiscale spatial
structure, and training of additional output branches. These branches predict
coarse velocity models, interface locations, local velocity anomalies, and
fine-scale velocity variations. Their outputs are compared with the reference
velocity models and corresponding structural targets derived from them.

For MC dropout and the deep ensemble, optimization uses AdaMW
\citep{loshchilov2019decoupled} with an initial learning rate of
$1.2\times10^{-4}$, cosine learning-rate decay \citep{loshchilov2017sgdr}, weight decay of
$3\times10^{-5}$, and batches of ten examples. With 10,000 training pairs,
training runs for at most 110 epochs, with early stopping after 18 epochs
without improvement in validation root-mean-square error (RMSE).
An exponential moving average of the parameters, with decay 0.995, is maintained,
and the checkpoint is selected by validation RMSE. For the training-size test,
the epoch limit and early-stopping criterion are scaled inversely with the
number of training pairs.

Both MC dropout and the deep ensemble use the backbone architecture described
above directly for velocity prediction. MC dropout uses a dropout probability
of 0.15 in the convolutional blocks and attention layers, with 128 stochastic
forward passes per observation at the prediction stage. The deep ensemble contains
16 copies of this backbone, trained independently with different random
initializations and minibatch orders and with dropout disabled.

\begin{figure}[!htbp]
\centering
\includegraphics[width=\linewidth]{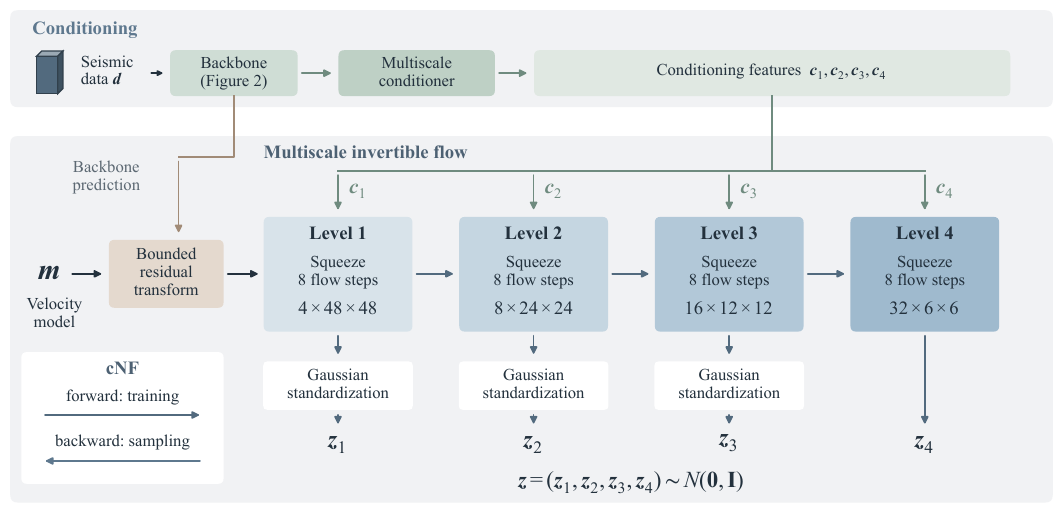}
\caption{\textbf{Conditional normalizing flow architecture.}
The conditioning network uses the backbone in Figure~\ref{fig:backbone}
to construct feature maps $\bm c_1,\ldots,\bm c_4$ at four spatial scales.
A bounded residual transform
uses the backbone's velocity prediction as a reference. The flow contains
four levels, each with a spatial squeeze and eight invertible steps. The
dimensions shown within each level denote channels $\times$ height $\times$
width after squeezing and before channel splitting. After
the first three levels, half of the channels continue to the next level and
the other half are standardized using a conditional Gaussian whose parameters
depend on the retained channels and conditioning features. The last level
supplies the remaining latent variables. Together, the four latent groups follow
a standard multivariate normal distribution. In the diagram, forward denotes
the training direction, $\bm z=G_{\btheta}^{-1}(\m;\dd)$, used to evaluate the
conditional density. Backward denotes sampling,
$\m=G_{\btheta}(\bm z;\dd)$, with the observation held fixed.}
\label{fig:cnf-architecture}
\end{figure}

For the cNF methods, the same point-estimate objective is used to pretrain the
backbone. A conditioning network combines the final decoder features, globally
pooled bottleneck features, and predicted velocity, interface, and local anomaly
maps to produce conditioning features at four spatial scales
(Figure~\ref{fig:cnf-architecture}). These features guide the flow in generating
velocity samples for a given seismic observation. The flow contains four levels
with eight invertible steps per level. Each step combines activation
normalization, an invertible $1\times1$ convolution, and conditional affine
coupling \citep{dinh2017density,kingma2018glow}. A bounded residual transform uses the backbone prediction as a
reference.
The backbone, conditioning network, and flow parameters are then trained jointly
using the conditional negative log-likelihood in
Section~\ref{sec:conditional-flow}. The cNF ensemble contains 16 members, each
initialized from a separately pretrained backbone.

\subsubsection{Evaluation metrics}\label{sec:metrics}

Velocity predictions and reference velocity models are evaluated in physical
units. For one observation $\dd$ with reference model $\m$, let $j=1,\ldots,J$
index the velocity pixels and $m_j^{(s)}$ denote the predicted velocity at pixel
$j$ in prediction $s$. The mean and variance from $S$ predicted velocity models are
\begin{equation}\label{eq:metric-sample-moments}
    \widehat\mu_j=\frac{1}{S}\sum_{s=1}^{S}m_j^{(s)},
    \qquad
    \widehat\sigma_j^{\,2}=\frac{1}{S}\sum_{s=1}^{S}
                    \left(m_j^{(s)}-\widehat\mu_j\right)^2.
\end{equation}
For DE, all $K$ members are evaluated, so $S=K$ and
$\widehat\mu_j=\mu_j(\dd)$, the exact mean of the represented mixture at pixel $j$.

Reconstruction accuracy is measured by the mean absolute error (MAE) of the
mean of predictions:
\begin{equation}\label{eq:metric-mae}
    \mathrm{MAE}=\frac{1}{J}\sum_{j=1}^{J}
                         \left|\widehat\mu_j-m_j\right|.
\end{equation}
MAE is reported in m/s, with smaller values indicating more accurate velocity
reconstruction. For a deterministic FWI reconstruction, the predicted velocity
replaces $\widehat\mu_j$ in the same expression.

The spatial average predictive variance for one observation is
\begin{equation}\label{eq:metric-mean-variance}
    V_{\mathrm{avg}}(\dd)=\frac{1}{J}\sum_{j=1}^{J}\widehat\sigma_j^{\,2}.
\end{equation}
The within-member and between-member variances of a cNF ensemble are
averaged over pixels in the same way, giving $\overline{\mathcal A}(\dd)$
and $\overline{\mathcal E}(\dd)$. Variance curves report averages of these
quantities over test velocity models, in $(\mathrm{m/s})^2$.
The component estimates retain the finite-sampling correction for estimating
member means from latent draws; their sum can therefore differ slightly
from the variance of the pooled draws.

Calibration is examined using the probability integral transform (PIT)
\citep{gneiting2007probabilistic}. The stored evaluation uses a randomized rank
version, which compares the reference velocity with the predictive draws at
each pixel:
\begin{equation}\label{eq:metric-randomized-pit}
    u_j=\frac1{S+1}\left(
       \displaystyle\sum_{s=1}^{S}\mathbf{1}\{m_j^{(s)}<m_j\}
       +\eta_j\!\left(1+\displaystyle\sum_{s=1}^{S}
                                   \mathbf{1}\{m_j^{(s)}=m_j\}\right)\right),
    \qquad \eta_j\sim\mathcal{U}(0,1).
\end{equation}
Here $\mathbf{1}\{\cdot\}$ is the Iverson bracket and the $\eta_j$ are
independent auxiliary random draws. The randomization accounts for finite
sample ranks and tied velocity values. When the predictive distribution is
imperfect, these rank-based diagnostics can also depend on the number of
predictive samples. The empirical cumulative distribution
function (CDF) of these values across pixels is
\begin{equation}\label{eq:metric-pit-cdf}
    \widehat F_{\mathrm{PIT}}(u)
    =\frac{1}{J}\sum_{j=1}^{J}\mathbf{1}\{u_j\leq u\},
    \qquad 0\leq u\leq1.
\end{equation}
The diagonal $\widehat F_{\mathrm{PIT}}(u)=u$ is the uniform-PIT reference.
Agreement with this reference assesses marginal calibration; it does not
establish agreement of the joint spatial distributions.

The reported coverage diagnostic is also computed from the randomized PIT
values. At nominal probability $\gamma$, it is
\begin{equation}\label{eq:metric-pit-coverage}
    \mathrm{Coverage}(\gamma)
    =\frac{1}{J}\sum_{j=1}^{J}
      \mathbf{1}\!\left\{\frac{1-\gamma}{2}\leq u_j
                              \leq\frac{1+\gamma}{2}\right\}.
\end{equation}
It measures the fraction of reference velocities whose randomized ranks fall
within the central PIT interval. The reported nominal probabilities are
$\gamma=0.50,\,0.80$ and $0.95$. The calibration reference is
$\mathrm{Coverage}(\gamma)=\gamma$; values below $\gamma$ indicate undercoverage.

\subsection{Multi-scale full-waveform inversion}\label{sec:conventional-fwi}

For comparison with the ML-based inversion results, multi-scale FWI
\citep{virieux2009overview} was also performed on 15 velocity models from the
test set.
The inversions use a finite-difference solver for the 2D constant-density acoustic
wave equation, with CPML absorbing boundaries on all four sides.

The FWI configuration uses a $96\times96$ grid with 9~m spacing and
a 30-cell absorbing boundary. The acquisition comprises 24 sources at 27~m depth
and 94 receivers at 9~m depth, with 9~m receiver spacing. All 24 shots contribute
to each velocity update. The recording contains 4278 time samples at 0.9~ms
intervals, corresponding to approximately 3.85~s, and the source is a Ricker
wavelet with a peak frequency of approximately 13~Hz. Archived runs include
variations in temporal sampling and frequency limits.

Synthetic observations are generated without added noise from reference velocity
models smoothed by a Gaussian filter with a standard deviation of one grid cell.
Each inversion starts from a horizontally uniform velocity profile obtained by
averaging the reference velocity horizontally at each depth. The saved initial
velocity models therefore incorporate depth-dependent information from the
reference models.

The objective combines a normalized least-squares waveform misfit with total
variation regularization \citep{rudin1992nonlinear}. Frequency continuation progressively increases the
low-pass cutoff, typically from 3 to 22~Hz. Gradients w.r.t.\ $\m$ are computed using the
adjoint-state method \citep{plessix2006review}, then spatially smoothed and weighted by depth.
Early arrivals are muted, and low-frequency stages restrict the data
misfit to receivers near each source. Each inversion required approximately 15~min on an
NVIDIA Blackwell GPU. Each inversion returns one reconstructed
velocity model.

Differences in acquisition and the reference-based initialization used for FWI
limit direct comparisons of reconstruction accuracy between FWI and ML.

\section{Results}\label{sec:results}
\subsection{Direct comparison of reconstructions and reported uncertainty}\label{sec:direct-comparison}
\label{sec:fwi-accuracy-comparison}\label{sec:ml-uncertainty-comparison}
The reconstructed velocity models, obtained by averaging the predictions for
each ML method, showed similar large-scale structures. The methods nevertheless
reported different magnitudes and spatial patterns of uncertainty. The direct ML comparison used
all 500 test velocity models, with the same seismic observation supplied to every
method: 100 noise-free examples and 400 examples with Gaussian noise at SNR
between 10 and 40~dB.
Table~\ref{tab:uq-framework} summarizes the sampling procedures, sample counts, and
uncertainty terms represented by the four ML methods.

\begin{table}[!hbp]
\centering
\small
\caption{\textbf{Sampling and represented uncertainty of the four ML methods.}}
\label{tab:uq-framework}
\renewcommand{\arraystretch}{1.2}
\begin{tabular}{@{}>{\raggedright\arraybackslash}p{0.16\linewidth}
                  >{\raggedright\arraybackslash}p{0.20\linewidth}
                  >{\raggedright\arraybackslash}p{0.33\linewidth}
                  >{\raggedright\arraybackslash}p{0.23\linewidth}@{}}
\toprule
Method & What varies during prediction & Sampling per observation & Reported term\\
\midrule
MC dropout & Dropout masks & 128 stochastic forward passes & $\mathcal E$ (predictor epistemic proxy)\\
\addlinespace
Deep ensemble & Trained network members & 16 predictions, one per trained member & $\mathcal E$ (predictor epistemic proxy)\\
\addlinespace
Single cNF & Latent variable & 128 latent draws & $\mathcal A$ (aleatoric estimate)\\
\addlinespace
cNF ensemble & Network members and latent variable & 128 predictions from new latent draws, randomly allocated across 16 members (at least 2 per member) & $\mathcal A$ and $\mathcal E$ (reported separately and in sum)\\
\bottomrule
\end{tabular}
\end{table}

\begin{figure}[!htbp]
\centering
\includegraphics[width=\linewidth]{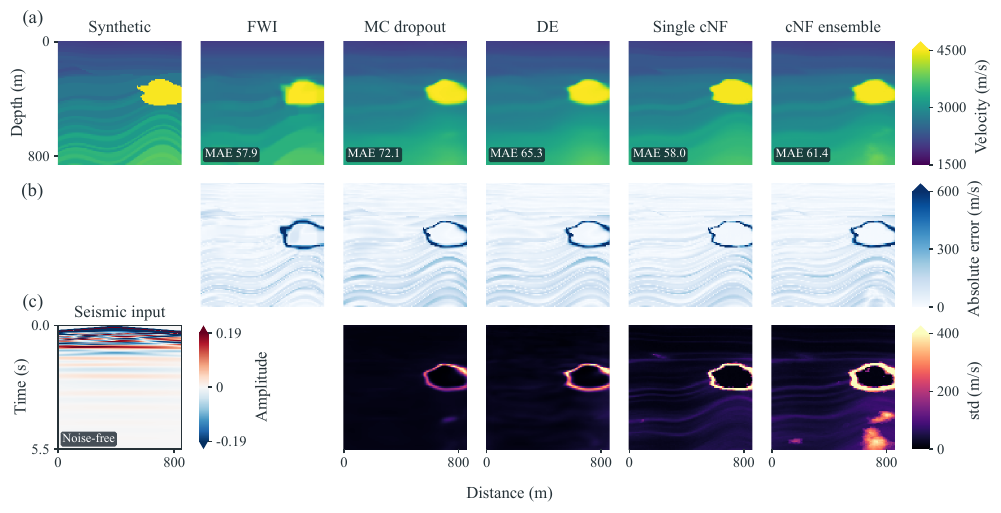}
\caption{\textbf{Reconstructions and uncertainty for a velocity model containing a small salt body.}
Rows show (a) the original reference, the FWI reconstruction, and the mean of
predictions from each ML method; (b) absolute errors against the original reference; and
(c) uncertainty expressed as the standard deviation %
of ML predictions.
The square at the left of (c) shows the fifth of the ten shot gathers used
as network input.}
\label{fig:spatial-comparison}\label{fig:spatial-m8676}
\end{figure}

The ML reconstructions were first compared with multi-scale FWI, which was
performed on 15 velocity models from the test set.
Both approaches used noise-free inputs, and all reconstructions
were evaluated against the same original, unsmoothed velocity model in each case.
Figure~\ref{fig:spatial-m8676} shows an example velocity model from this subset.
The FWI reconstructions and the mean of predictions from each ML method
recovered the major structures.
Reconstruction errors and differences were concentrated along the salt-body
boundary and surrounding layer interfaces.
The standard deviation maps shared broadly similar spatial features across methods, with elevated values mainly along layer interfaces and
salt-body boundaries, as well as in areas with larger absolute errors.
MC dropout and the deep ensemble generally produced
lower standard deviations than the cNF methods, with the cNF ensemble
reporting the highest overall uncertainty.
These magnitudes reflect different uncertainty terms and are not directly
interchangeable; even MC dropout and DE provide epistemic proxies specific to
their trained networks and sampling mechanisms.

The FWI comparison does not provide a controlled accuracy ranking. Acquisition
settings differ, and the FWI initialization incorporates a depth profile derived
from the reference velocity (Section~\ref{sec:conventional-fwi}). Moreover, FWI
returns a point estimate obtained by minimizing its waveform-misfit and
regularization objective, whereas the displayed ML reconstructions average
network or latent-variable predictions. Such averaging tends to smooth boundaries
when the predictions disagree. Overall, the mean of predictions from each
ML method achieved
reconstruction accuracy comparable to multi-scale FWI in these comparisons.

\begin{figure}[!htbp]
\centering
\includegraphics[width=\linewidth]{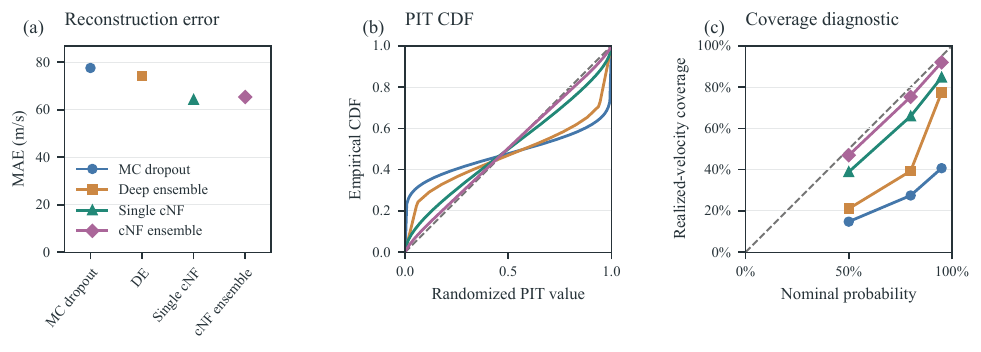}
\caption{\textbf{Predictive-distribution diagnostics for the complete test set.}
(a) Mean absolute error of the mean of predictions.
(b) Mean empirical cumulative distribution function (CDF) of randomized
probability integral transform (PIT) values across velocity pixels.
(c) Realized-velocity coverage at nominal probabilities 50\%, 80\% and 95\%,
computed from the PIT values. Dashed diagonals show the
uniform-PIT and nominal-coverage references.}
\label{fig:distribution-diagnostics}
\end{figure}

Table~\ref{tab:fwi-ml-accuracy} reports reconstruction accuracy for both the
15-model FWI comparison and the complete 500-model test set.
Across the complete test set, the cNF methods had lower mean MAEs than MC
dropout and the deep ensemble, with similar errors for the single cNF and
cNF ensemble (Figure~\ref{fig:distribution-diagnostics}a). The mean MAE
exceeded the median in both groups because high-error cases, including complex
salt-bearing velocity models, raised the average. The median was less sensitive
to these cases and better represented the typical reconstruction error.

\begin{table}[!htbp]
\centering
\small
\caption{\textbf{Reconstruction accuracy on the FWI comparison subset and the complete test set.}
MAE is computed per velocity model against the original, unsmoothed reference
and summarized in m/s. The 15-model comparison uses noise-free inputs;
FWI and ML have different acquisitions and initialization procedures.
The complete test set contains 500 velocity models: 100 observations
are noise-free and 400 have Gaussian noise at SNR between 10 and 40~dB.
}
\label{tab:fwi-ml-accuracy}
\begin{tabular}{@{}lrrrr@{}}
\toprule
& \multicolumn{2}{c}{FWI subset (15 models)} & \multicolumn{2}{c}{Full test set (500 models)}\\
\cmidrule(lr){2-3}\cmidrule(l){4-5}
Method & Median MAE & Mean MAE & Median MAE & Mean MAE\\
\midrule
Multi-scale FWI & 57.9 & 73.1 & --- & ---\\
MC dropout & 55.0 & 73.6 & 58.2 & 77.6\\
Deep ensemble & 52.3 & 70.0 & 56.2 & 74.3\\
Single cNF & 38.7 & 61.8 & 47.7 & 64.2\\
cNF ensemble & 40.6 & 62.1 & 47.1 & 65.4\\
\bottomrule
\end{tabular}
\end{table}

Beyond the mean and standard deviation, PIT and coverage assess where the
reference velocities fall within the represented predictive distributions
(Figure~\ref{fig:distribution-diagnostics}b,c). An ideal PIT distribution is
uniform on $[0,1]$, so its CDF follows the diagonal.
MC dropout and the deep ensemble represent between-predictor variability.
Their PIT CDFs lay above the diagonal at low PIT values and below it at high
values. This pattern indicates a concentration of reference velocities near
the lower and upper extremes of the sampled predictions. The cNF curves
were closer to the diagonal, with the cNF ensemble showing the smallest
departures across most of the PIT range.
Coverage provided a complementary summary of these differences. All four
methods fell below the nominal levels of 50\%, 80\%, and 95\%.
At the 95\% level, coverage was 40.7\% for MC dropout and 77.4\% for the deep
ensemble, compared with 84.7\% for the single cNF and 92.0\% for the cNF
ensemble. The same ordering held at 50\% and 80\%.
Nevertheless, its coverage remained below all three nominal levels,
indicating residual mismatch despite its larger reported standard deviations.
PIT and coverage are aggregate, pixelwise diagnostics; they do not separately establish the accuracy of the
aleatoric and epistemic variance terms. The number of predictions also
affects the numerical comparison: DE uses 16, whereas the other methods
use 128 (Table~\ref{tab:uq-framework}), giving different randomized-rank
resolutions, particularly near the PIT endpoints.

The single cNF and cNF ensemble had similar reconstruction errors
(Table~\ref{tab:fwi-ml-accuracy}), yet the ensemble showed closer agreement
with both the uniform-PIT and nominal-coverage references. The ensemble also
separated its total variance into within-member (aleatoric) and between-member
(epistemic) terms. Across the 500 test velocity models, the between-member
fraction of total variance averaged 22.8\%, leaving an average 77.2\%
within-member contribution. The larger contribution thus came from variability
within the learned conditional distributions, while the smaller between-member
term provided an epistemic proxy for uncertainty in the learned inverse
relation. Note that these fractions describe the fitted ensemble at the given training set [Eq.~(3)]. They exclude variation of its mean under resampling of the training set [Eq.~(4)].

The computational costs also differed (Table~\ref{tab:computational-cost}).
MC dropout stores one backbone but requires repeated stochastic passes.
The deep ensemble stores 16 backbones, while each cNF additionally contains
a conditioning network and an invertible flow. Training used NVIDIA GH200
GPUs, with costs accumulated across ensemble members and cNF pretraining
stages.
Prediction times were measured on one Quadro RTX 6000 GPU in FP32.
Among the tested methods, MC dropout required the fewest parameters and the
shortest training time, but provided only an epistemic proxy. The cNF ensemble was the only method evaluated here that reported both components of Eq.~(3). It also required the most parameters and the longest training time.

\begin{table}[!htbp]
\centering
\small
\caption{\textbf{Network size and recorded computational cost of the ML methods.}}
\label{tab:computational-cost}
\renewcommand{\arraystretch}{1.15}
\begin{tabular}{@{}lrrr@{}}
\toprule
Method & Parameters (millions) & Training (GPU h) & Prediction (s/input)\\
\midrule
MC dropout & 27.63 & 0.85 & 0.533\\
Deep ensemble & $16\times27.63$ & 11.78 & 0.191\\
Single cNF & 30.97 & 4.35 & 0.130\\
cNF ensemble & $16\times30.97$ & 66.44 & 0.622\\
\bottomrule
\end{tabular}
\end{table}
\FloatBarrier
\subsection{Uncertainty terms across training-set sizes}\label{sec:training-size-results}

Limited training data are one source of epistemic uncertainty about the
learned inverse relation. The training-size experiment therefore examined
how increasing the available training information affected reconstruction
accuracy, represented variance terms, and predictive-distribution diagnostics. MC dropout,
the deep ensemble, and a cNF ensemble were trained on nested sets of 1,000,
2,500, 5,000, and 10,000 model--data pairs and evaluated on the same 500 test
velocity models and observations used in Section~\ref{sec:direct-comparison}.
This experiment used five cNF members at every size.

\begin{figure}[!htbp]
\centering
\includegraphics[width=0.672121\linewidth]{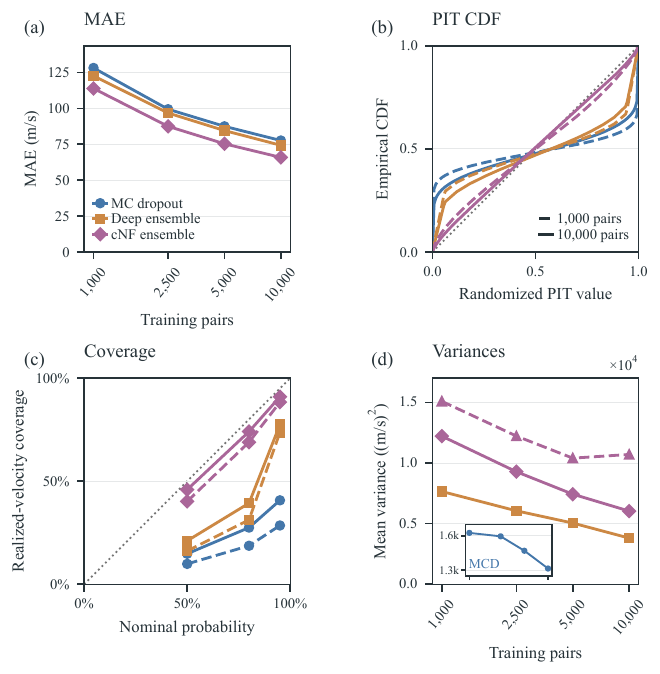}
\caption{\textbf{Effect of training-set size on reconstruction accuracy, variance terms, and predictive-distribution diagnostics.}
(a) Mean absolute error for nested training sets of 1,000, 2,500, 5,000 and
10,000 pairs. (b) Mean empirical CDF of randomized PIT values.
(c) PIT-based coverage at nominal probabilities of 50\%, 80\% and 95\%.
Panels (b,c) compare 1,000 pairs (dashed lines) with 10,000 pairs (solid lines);
dotted diagonals indicate the uniform-PIT and nominal-coverage references.
(d) Mean predictive variances for MC dropout (MCD) and DE, and within-member
(A; aleatoric estimate; purple dashed line, triangles) and between-member
(E; epistemic proxy; purple solid line, diamonds) variances for the five-member
cNF ensemble. The MC dropout curve is shown only in the inset in (d).}
\label{fig:training-size}
\end{figure}

The three methods followed similar downward MAE trends as the training set
grew, with the cNF ensemble maintaining the lowest error at every training
size (Figure~\ref{fig:training-size}a). Despite the reduction in reconstruction
errors, the PIT CDFs retained
broadly similar shapes between 1,000 and 10,000 training pairs
(Figure~\ref{fig:training-size}b,c). MC dropout and the deep ensemble retained
substantial departures from the uniform-PIT reference at both training sizes.
The cNF ensemble's PIT curves lay closer to the diagonal.
Coverage increased between these two training sizes for all three methods
at each reported nominal probability. Nevertheless, all remained below the
nominal coverage levels, with larger departures for MC dropout and the deep
ensemble than for the cNF ensemble.

The mean predictive variances of MC dropout and the deep ensemble decreased
as the training set grew (Figure~\ref{fig:training-size}d). These decreases indicate reduced predictor disagreement
$\mathcal E$ as more training information became available,
although they do not directly quantify the finite-sample
epistemic contribution in Eq.~(4). The cNF ensemble further allows the
two represented variance terms to be examined separately. The within-member
variance decreased over the smaller training sizes and appeared to plateau
between 5,000 and 10,000 pairs. The between-member variance continued to
decrease. Training-set size can affect network convergence and the accuracy
of the learned conditional distributions. For a fixed geological prior and observation law, the target
conditional variance $\operatorname{var}_{p(\m\mid\dd)}(\m)$
at a given observation $\dd$ is independent of training-set
size. Its learned approximation $\mathcal A(\dd,\mathcal D)$,
however, depends on the available training data. The observed
decrease in the aleatoric estimate may therefore reflect
improved learning of the conditional distribution, even though
the underlying aleatoric uncertainty remains unchanged. The plateau in the aleatoric estimate may therefore reflect
diminishing changes in the learned conditional variance as more training
information becomes available, while the epistemic proxy continues to decline.

\subsection{Uncertainty terms across observation-noise levels}\label{sec:noise-level-results}

The responses of different uncertainty terms to observation noise were
further examined. The same 500 test velocity models were evaluated using
noise-free observations and observations with independent Gaussian noise with SNR at
30, 20, and 10~dB. These noise conditions were included in the training setup.

\begin{figure}[!htbp]
\centering
\includegraphics[width=0.643\linewidth]{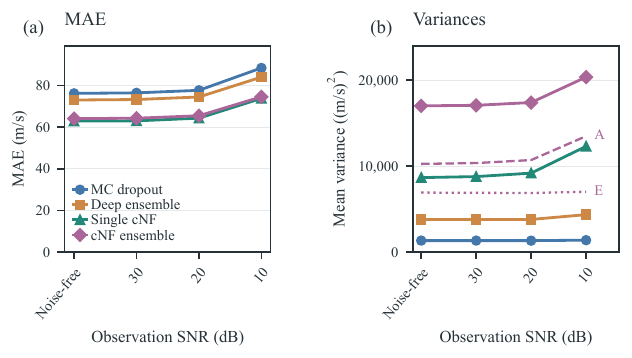}
\caption{\textbf{Response to observation noise at fixed training size.}
The same 500 velocity models are evaluated using noise-free observations and
Gaussian noise with SNR of 30, 20 and 10~dB. (a) Mean absolute error.
(b) Mean predictive variance for each method (solid lines), with
the cNF ensemble's within-member (A; dashed) and between-member (E; dotted)
terms.}
\label{fig:observation-noise}
\end{figure}

MAEs were relatively stable from noise-free inputs up to an SNR of 20~dB, with a slight
increase at 10~dB (Figure~\ref{fig:observation-noise}a). This pattern indicates
the robustness of the reconstructions against moderate observation noise.
The single cNF and cNF ensemble showed similar MAEs across these conditions.
PIT and coverage retained the broad differences between methods reported in
Section~\ref{sec:direct-comparison} and are therefore not displayed here.

Both cNF constructions reported larger predictive variances as noise
increased, whereas the epistemic proxies from MC dropout and DE varied
comparatively little (Figure~\ref{fig:observation-noise}b). Within the cNF
ensemble, most of the increase came from the within-member (aleatoric)
variance, while its between-member (epistemic) variance also remained
comparatively stable. Broader conditional velocity distributions for noisier
inputs are consistent with reduced observational constraints on the velocity
model. This response supports the role of the within-member term in
representing observation-related aleatoric variability. The weaker noise
sensitivity of the epistemic proxies is consistent with their distinct role
in representing uncertainty about the learned inverse relation within the
tested noise range.

\subsection{Propagated observation uncertainty under repeated measurements}\label{sec:repeated-measurements}
The propagation of aleatoric observation noise into the mean of predictions
was further examined by adding different noise realizations to the same
noise-free seismic data. For each of 50 randomly selected test velocity models,
$R=128$ independent noise realizations were generated at each of three SNRs:
30, 20, and 10~dB.

\begin{figure}[!htbp]
\centering
\includegraphics[width=0.677693\linewidth]{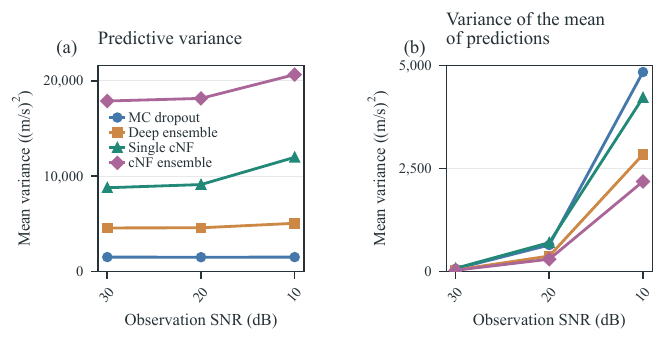}
\caption{\textbf{Predictive variance and propagated observation uncertainty.}
(a) Spatially averaged predictive variance $V_{\mathrm{pred}}$.
(b) Spatially averaged variance of the mean of predictions across observation-noise
realizations, $V_{\mathrm{noise}}$, as defined in
Equation~\ref{eq:repeated-noise-variances}. For each of 50 fixed velocity
models, 128 independent noise realizations are evaluated at each SNR.
Each realization uses all 16 member predictions for DE and 128 predictive
draws for each other method.}
\label{fig:repeated-noise}
\end{figure}

Two variances were compared. For one velocity model, let
$\widehat\mu_j^{(r)}$ and $\widehat\sigma_j^{(r)2}$ denote the mean of predictions
and their variance at pixel $j$ for noise realization $r$. The spatially
averaged predictive variance and variance of the mean of predictions are
\begin{equation}\label{eq:repeated-noise-variances}
\begin{aligned}
 V_{\mathrm{pred}}&=\frac{1}{J}\sum_{j=1}^{J}
                   \frac{1}{R}\sum_{r=1}^{R}\widehat\sigma_j^{(r)2},\\
 V_{\mathrm{noise}}&=\max\!\left\{
       \frac{1}{J}\sum_{j=1}^{J}
       \widehat{\Var}_r\!\left(\widehat\mu_j^{(r)}\right)
       -C_S,\,0\right\}.
\end{aligned}
\end{equation}
Here $\widehat{\Var}_r$ is the sample variance across noise
realizations, with denominator $R-1$. The correction is $C_S=0$ for DE,
whose mean uses all 16 members directly, and
$C_S=V_{\mathrm{pred}}/(S-1)$ for methods using $S=128$ predictive draws.
The latter subtracts the estimated contribution of finite predictive
sampling. Its independent-draw assumption is approximate for the cNF
ensemble because member counts are constrained. Both quantities are
averaged over the 50 velocity models for Figure~\ref{fig:repeated-noise}.

The two variances responded differently to increasing noise. MC dropout's
predictive variance remained nearly constant, while the variance of its
mean of predictions increased substantially. DE also showed a much larger
relative increase in the variance across noise realizations than in its
predictive variance. Predictions could therefore change substantially
between repeated observations without a comparable increase in the
variance assigned to each observation.
The cNF methods showed increases in both quantities. At each tested SNR,
the cNF ensemble combined the largest predictive variance with the smallest
variance of the mean of predictions across noise realizations. Broader
predictive distributions thus coexisted with a more stable mean of predictions
under repeated observations. Variability across these means characterizes
the propagation of aleatoric observation noise through the learned inverse
predictor; it does not directly measure the conditional velocity variance
for a fixed observation. It also differs from the finite-sample epistemic term in Eq. (4), which measures variability of the predictive mean across training samples with the observation held fixed. The width of a predictive distribution and the
stability of its mean across repeated observations therefore provide
complementary information.

\FloatBarrier

\section{Discussion}\label{sec:discussion}

\subsection{What the compared uncertainty estimates mean}\label{sec:interpretation}

Methods with similar velocity prediction accuracy can report uncertainty
estimates that represent different quantities. The shared spatial features of the
standard deviation maps in Section~\ref{sec:direct-comparison} therefore do
not make their magnitudes interchangeable. In the implementations examined
here, MC dropout and DE vary the predictor at fixed seismic data and provide
epistemic proxies through disagreement between velocity predictions. A single
cNF instead samples velocity models from a learned conditional distribution
at fixed network parameters, providing an aleatoric estimate that represents
ambiguity associated with observation noise and inverse non-uniqueness.
The cNF ensemble combines this within-member variability with disagreement
between member means.
The meaning of a reported variance thus depends on which quantities vary
during prediction and which remain fixed. Research reports should explain these choices and, where both components are represented, distinguish their
contributions to the total variance.

The training-size and observation-noise experiments provide complementary
support for this interpretation.  As training-set
size increased, MC-dropout and DE predictive variances decreased,
as did the cNF between-member variance (Section~4.2). The cNF within-member variance
appeared to plateau over the two largest training sizes, but increased
when observation noise became stronger
(Section~\ref{sec:noise-level-results}). Together, these responses are
consistent with a distinction between limited knowledge of the inverse
relation and the conditional velocity ambiguity that the learned relation
represents.

The observed reduction in predictor disagreement is consistent
with reduced epistemic uncertainty about the learned inverse
relation. It does not, however, establish a decrease in the
finite-sample epistemic term of Eq.~(4). Indeed, even if all
predictors agreed on each training set, their common
reconstruction could still vary substantially from one
training set to the next.

Changes in the aleatoric estimate with training size can reflect
improved estimation of conditional variability. Increasing training size does
not itself change the geological distribution or how seismic observations
are generated, including the acquisition settings and noise distribution.
Training-set size also affects optimization, so the
observed trends may reflect both additional training information and changes
in network convergence. The apparent plateau over the tested range does not
necessarily indicate full convergence to the underlying conditional variance.

Repeated measurements clarify a further distinction between conditional
velocity variability and the propagation of observation noise through a
predictor (Section~\ref{sec:repeated-measurements}). Variance of the mean
of predictions across noise realizations is associated with aleatoric
observation noise, and its magnitude depends on the predictor's sensitivity
to that noise. It does not directly measure velocity variability conditional
on one fixed observation. The marked increase in this variance for MC
dropout, despite little change in its predictive variance, illustrates that
the two quantities can respond differently.

These distinctions affect how prediction accuracy and uncertainty
diagnostics should be interpreted. MAE assesses the mean velocity prediction,
whereas PIT and coverage assess the positions of reference velocities
within the represented predictive distributions
(Section~\ref{sec:direct-comparison}). A larger reported variance alone
does not establish a more accurate uncertainty estimate. The undercoverage
of MC dropout and DE shows limited coverage of realized velocities by
their velocity predictions, but does not separately diagnose the
accuracy of their epistemic proxies; these implementations represent only
between-predictor variability. Similarly, the closer agreement of the cNF
ensemble with nominal coverage describes its combined predictive
distribution.

\subsection{Importance-weight collapse}\label{sec:is-collapse}

\begin{figure}[!htbp]
\centering
\includegraphics[width=\linewidth]{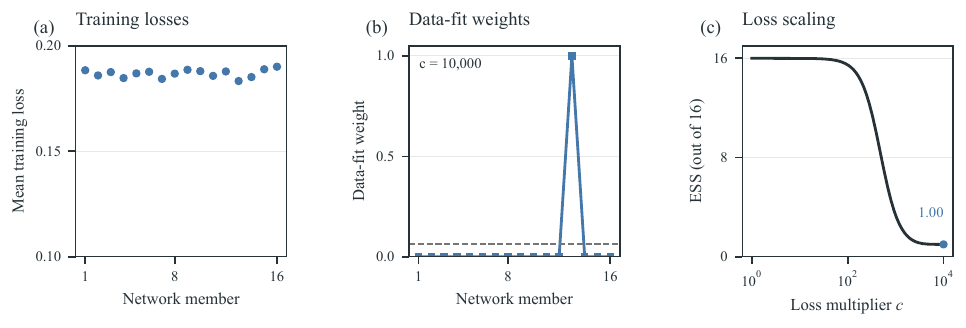}
\caption{\textbf{Loss scaling and weight concentration in the deep ensemble.}
(a) Recorded mean training losses of 16 DE networks.
(b) Data-fit-only weights for $c=N=10{,}000$; the dashed line indicates equal weights.
(c) Data-fit effective sample size $\mathrm{ESS}(c)$ as the loss multiplier
$c=\beta N$ varies.}
\label{fig:is-diagnostics}
\end{figure}

Importance sampling (IS) reweights sampled predictors to account for
differences between their sampling distribution and a specified target
\citep{kahn1953methods}.
Predictors receive greater relative weight when their parameter values are
underrepresented by the sampling distribution relative to the target.
An IS correction was further explored for the deep ensemble following
\citet{qu2024uncertainty}. The weights computed from the loss contribution
concentrated on one of the 16 members (Figure~\ref{fig:is-diagnostics}b).
The largest weight was approximately 0.99996. For deterministic predictors,
the weighted predictive distribution collapses to a single velocity prediction and its
between-predictor variance vanishes as that member's weight approaches one.

Despite this concentration, the 16 networks attained similar training
losses, ranging from 0.1833 to 0.1901 (Figure~\ref{fig:is-diagnostics}a).
The complete importance ratios and normalized weights are
\begin{equation}\label{eq:is-weights}
r_k=\frac{\exp[-N\bar\ell_k]p_0(\btheta_k)}
          {\widehat q_T(\btheta_k)},
\qquad
\alpha_k=\frac{r_k}{\sum_{k'=1}^{K}r_{k'}},
\end{equation}
where $\bar\ell_k$ is the average composite training loss of network $k$,
$N=10{,}000$ is the number of training pairs, and $K$ is the number of
ensemble members. Here $p_0$ is the specified Gaussian parameter prior,
and $\widehat q_T$ estimates the parameter proposal density after $T$ training
updates.
To isolate the loss contribution, panels (b,c) use
\begin{equation}\label{eq:is-loss-scaling}
a_k(c)=\frac{\exp[-c\bar\ell_k]}{\sum_{k'=1}^{K}\exp[-c\bar\ell_{k'}]},
\qquad
\log\frac{a_k(c)}{a_{k'}(c)}=-c(\bar\ell_k-\bar\ell_{k'}).
\end{equation}
Panel (b) uses $c=N=10{,}000$. An average-loss difference of only $0.001$
then becomes a log-weight difference of $10$, giving a weight ratio of
$e^{10}\approx22{,}000$ in favor of the lower-loss network.
Thus, multiplication by the training-set size followed by exponentiation
can turn small loss differences into strongly unequal weights.

Because the training losses are similar, such unequal weights mainly reflect the scaling by $N$ rather than a substantial difference in training fit. One practical way to moderate this effect is to use $c=\beta N$ with
$0<\beta<1$. Figure~\ref{fig:is-diagnostics}c shows that smaller multipliers
increase the data-fit effective sample size \citep{martino2017effective},
$\mathrm{ESS}(c)=(\sum_{k=1}^{K}a_k(c)^2)^{-1}$,
from near one toward the 16-member limit of equal weights.
This diagnostic differs from $\mathrm{ESS}_{\mathrm{IS}}=(\sum_{k=1}^{K}\alpha_k^2)^{-1}$,
which uses the complete importance weights.
However, reducing $\beta$ changes the target distribution. Even with a
genuine likelihood, it produces a tempered posterior \citep{friel2008marginal} rather than the
original Bayesian posterior. Moreover, tempering the loss contribution
alone does not guarantee that the complete importance weights
will be well balanced, since the prior-to-proposal density
ratio may itself vary substantially across ensemble members.

\subsection{Limitations and scope of interpretation}\label{sec:limitations}

The experiments support the interpretation of the represented uncertainty
terms, but their numerical magnitudes have not been independently validated
against a reference posterior or known term values, as these are unavailable.
The present tests also do not separately quantify the contributions of
observation noise and inverse non-uniqueness to the cNF aleatoric estimate.

Systematic prediction errors shared across predictors may remain unreflected in their
variance. For example, limited network expressiveness or shared choices of loss
function and optimization can produce similar systematic errors across
predictors, yielding a small variance despite biased reconstructions. A small
epistemic proxy therefore does not rule out shared prediction bias. The same limitation applies to disagreement among the
conditional means of the cNF ensemble members.

The finite-sample epistemic contribution in Eq.~(4) could
in principle be estimated by bootstrap resampling of the
training data and retraining the predictors. Isolating this
contribution would require controlling for variability arising
from random initialization, stochastic optimization, and
Monte Carlo estimation of the predictive mean.

For seismic interpretation, uncertainty near layer interfaces and anomaly
boundaries should be related to the source of variability represented by the
estimate. A predominantly epistemic contribution may motivate more
representative training examples, whereas a predominantly aleatoric
contribution may motivate improved observation quality or additional
acquisition information. Distinguishing these contributions could help
prioritize further investigation.

\section{Conclusions}\label{sec:conclusions}

This study compared representative ML-based UQ approaches, including MC dropout,
DE, a single cNF, and a cNF ensemble, for uncertainty analysis in 2D acoustic FWI.
Decomposing predictive uncertainty into epistemic and aleatoric terms
clarified the statistical meaning of the variability represented by each method.
Across methods, the mean of predictions recovered similar large-scale velocity
structures, with accuracy comparable to multi-scale FWI, whereas the accompanying uncertainty estimates had different
interpretations. For point-estimate networks, MC dropout and DE provide epistemic
proxies through predictor disagreement. A single cNF estimates conditional aleatoric variability,
whereas a cNF ensemble additionally provides an epistemic
proxy through disagreement among conditional means.
Increasing training-set size reduced predictor disagreement
in all three methods that represent it, while the cNF
ensemble's aleatoric estimate decreased initially and
appeared to plateau at larger training sizes.
 The early decrease and subsequent stabilization may
reflect changes in network convergence and the accuracy of learned conditional
distributions as training information increases. Stronger observation noise
increased the cNF aleatoric estimates, while the epistemic proxies remained
comparatively stable. These complementary responses support the proposed
interpretation of the aleatoric and epistemic terms. The finite-sample epistemic contribution associated with
variability of the mean reconstruction across training
samples of a given size remains unquantified in this paper.
Repeated-noise experiments distinguished conditional predictive variability from
the propagation of observation noise into the mean of predictions. The IS
analysis additionally showed that scaling small average-loss differences by
training-set size and exponentiating them can concentrate data-fit weights on a
single ensemble member. Such concentration suppresses between-member variance
without demonstrating that uncertainty about the inverse relation has been
resolved.
Together, these findings establish a framework for relating ML uncertainty
estimates to the information that constrains a seismic inversion. Identifying
the represented terms can guide method selection and help assess whether
poorly constrained features call for better training information or more
informative observations. This connection gives UQ a clearer role in assessing
the reliability of subsurface interpretations and informing decisions in energy
and environmental applications.

\section*{Acknowledgments}
The authors thank TotalEnergies EP Research \& Technology USA for supporting
this work and allowing its publication.

\section*{Declaration of AI use}
During manuscript preparation, OpenAI's Codex was used to assist with language
editing, manuscript organization, code development, and figure preparation.
The authors directed the research, made the final decisions on the interpretation
of the results and conclusions, and take full responsibility for the manuscript's
content.

\FloatBarrier
\bibliographystyle{apacite}
\bibliography{references}

\clearpage
\appendix
\makeatletter
\def\appendix@sectionprefix{\appendixname\space}
\renewcommand{\@seccntformat}[1]{%
  \csname appendix@#1prefix\endcsname\csname the#1\endcsname\quad}
\makeatother
\numberwithin{equation}{section}
\section{Notation}\label{app:notation}

Bold symbols denote vectors or matrices. Velocity means and variances are
pixelwise unless a spatial average is specified. Subscript $j$ identifies a
velocity pixel; sub%
script %
$s$ %
identifies a prediction draw%
.
When the training dataset $\D$ is held fixed, we suppress
the dependence on $\D$ in $\mu(\dd,\D)$, $\mathcal A(\dd,\D)$,
and $\mathcal E(\dd,\D)$, writing $\mu(\dd)$,
$\mathcal A(\dd)$, and $\mathcal E(\dd)$, respectively.

\begingroup
\small
\setlength{\parskip}{0pt}
\setlength{\tabcolsep}{5pt}
\renewcommand{\arraystretch}{1.18}
\begin{longtable}{@{}>{\raggedright\arraybackslash}p{0.28\linewidth}>{\raggedright\arraybackslash}p{0.68\linewidth}@{}}
\toprule
Symbol & Definition\\
\midrule
\endfirsthead
\toprule
Symbol & Definition (continued)\\
\midrule
\endhead
\midrule
\multicolumn{2}{r}{\footnotesize Continued on the next page}\\
\endfoot
\bottomrule
\endlastfoot

\multicolumn{2}{@{}l}{\textbf{Inverse problem and data}}\\*[2pt]
$\m,\ \widehat{\m}$ & Velocity model and its estimated reconstruction.\\
$\dd,\ \dd_0$ & Observed and noise-free seismic data.\\
$\bm F$ & Forward map, including seismic simulation and input preprocessing.\\
$\bm\varepsilon,\ \sigma_\varepsilon$ & Additive observation noise and its standard deviation per input value.\\
$\D,\ N=N_{\mathrm{train}}$ & Training dataset and number of model--data pairs, indexed by $n$.\\
$p(\m),\ p(\dd\mid\m),\ p(\dd)$ & Geological prior, model likelihood, and evidence.\\
$p(\m\mid\dd)$ & Target posterior over velocity models for a given observation.\\

\addlinespace
\multicolumn{2}{@{}l}{\textbf{Networks and predictive distributions}}\\*[2pt]
$\btheta,\ \widehat{\btheta},\ \btheta_k$ & Network parameters, their values after training, and trained parameters of member $k$.\\
$\bm f_{\btheta}(\dd),\ \bm\xi_s$ & Point-estimate inverse network and dropout masks for prediction pass $s$.\\
$p_{\btheta}(\m\mid\dd)$ & Conditional velocity distribution of a fixed predictor; also written $p(\m\mid\dd,\btheta)$.\\
$q_{\D}(\btheta)$ & Distribution over effective predictors for training set $\D$.\\
$p(\m\mid\dd,\D)$ & Predictive mixture over predictors trained on $\D$.\\
$\bar p(\m\mid\dd)$ & Predictive distribution averaged over training sets of size~$N$.\\
$\bm z,\ p_z$ & cNF latent vector and its standard normal base distribution.\\
$G_{\btheta},\ G_{\btheta}^{-1}$ & Conditional latent-to-velocity sampling map and velocity-to-latent training map.\\
$\mathcal L_{\mathrm{NLL}}$ & Mean conditional negative log-likelihood used to train a cNF.\\
$\mu_{\btheta}(\dd),\ V_{\btheta}(\dd)$ & Conditional mean and variance for one predictor; abbreviated $\mu_k,V_k$ for member $k$.\\
$\mu(\dd,\D),\ \widehat\mu(\dd)$ & Predictive mean and its estimate from sampled predictions; equal for direct DE evaluation.\\

\addlinespace
\multicolumn{2}{@{}l}{\textbf{Variance components and evaluation}}\\*[2pt]
$\mathcal A(\dd,\D)$ & Within-predictor variance averaged over predictors; the conditional aleatoric estimate.\\
$\mathcal E(\dd,\D)$ & Between-predictor variance of conditional means; the predictor epistemic proxy. $\widehat{\mathcal E}$ denotes its MC-dropout estimate.\\
$\operatorname{var}_{\D}[\mu(\dd,\D)]$ & Finite-sample epistemic proxy at fixed $\dd$ and $N$.\\
$\overline{\mathcal A},\ \overline{\mathcal E}$ & Spatial averages of the estimated within-member and between-member variances.\\
$J,\ K,\ R,\ S$ & Numbers of velocity pixels, ensemble members, noise realizations, and prediction draws, respectively.\\
$\widehat\sigma_j^{\,2},\ V_{\mathrm{avg}}$ & Sample predictive variance at pixel $j$ (divisor $S$) and its spatial average.\\
$V_{\mathrm{pred}},\ V_{\mathrm{noise}}$ & Spatial average predictive variance averaged over noise realizations, and corrected variance of the mean of predictions across realizations.\\
$C_S$ & Finite-predictive-sampling correction in the repeated-noise experiment.\\
$u_j,\ \gamma$ & Randomized  probability integral transform (PIT) value at pixel $j$ and nominal coverage probability.\\

\addlinespace
\multicolumn{2}{@{}l}{\textbf{Importance sampling}}\\*[2pt]
$p_0(\btheta)$ & Prior over network parameters, distinct from the geological prior $p(\m)$.\\
$T,\ \widehat q_T(\btheta)$ & Number of training updates and estimated final parameter proposal density.\\
$\bar\ell_k$ & Average composite training loss of member $k$.\\
$\beta,\ c=\beta N$ & Tempering factor and loss multiplier.\\
$r_k,\ \alpha_k$ & Complete importance ratio and its normalized weight, of member $k$.\\
$a_k(c)$ & Normalized data-fit-only weight, excluding prior and proposal factors.\\
$\mathrm{ESS}_{\mathrm{IS}},\ \mathrm{ESS}(c)$ & Effective sample sizes of the complete importance weights and data-fit-only weights, respectively.\\
\end{longtable}
\endgroup

\begingroup
\setlength{\parskip}{0.3\baselineskip plus 1pt minus 1pt}

\section{Law of total variance for Gaussian joint distribution}\label{app:lotv}

To illuminate Eq.\ \ref{eq:total-variance}, consider a very special, linear-model case.
Suppose a joint normal distribution 
\begin{equation}
    (\m,\btheta\mid\dd, \D)\sim\mathcal N\left(\begin{bmatrix}\boldsymbol\mu_{\m}\\\boldsymbol\mu_{\btheta}\end{bmatrix},\begin{bmatrix}\bm{C}_{\m}\hfill&\bm{B}\bm{C}_{\btheta}\\\bm{C}_{\btheta}\bm{B}^\intercal&\hfill\bm{C}_{\btheta}\end{bmatrix}\right)
\end{equation}
with 2 marginal-mean vectors and 3 marginal-covariance and regression-coefficient matrices \begin{eqnarray}
    \boldsymbol\mu_{\m}&=&\E[\m\mid\dd, \D],\\
    \boldsymbol\mu_{\btheta}&=&\E[\btheta\mid\dd, \D],\\
    \bm{C}_{\m}&=&\operatorname{cov}(\m,\m^\intercal\mid\dd, \D),\\
    \bm{C}_{\btheta}&=&\operatorname{cov}(\btheta,\btheta^\intercal\mid\dd, \D)\\
    \text{and}\qquad\bm{B}&=&\operatorname{cov}(\m,\btheta^\intercal\mid\dd, \D)\bm{C}_{\btheta}^{-1}.
\end{eqnarray}
Then the second term of \eqref{eq:total-variance} starts from the $\btheta$-informed mean-shifting \begin{equation}
    \E[\m\mid\dd,\btheta]=\boldsymbol\mu_{\m}+\bm{B}(\btheta-\boldsymbol\mu_{\btheta}),
\end{equation}
leading to the between-predictor epistemic variance
\begin{equation}
    \mathcal{E}(\dd)=\operatorname{diag}\bm{C}_{\m}-\mathcal{A}(\dd)=\operatorname{diag}\left(\bm{B}\bm{C}_{\btheta}\bm{B}^\intercal\right)    
\end{equation}
that is also the variance ``explained’' by $\btheta$, and just maps $\bm{C}_{\btheta}$ to the model space.
In this case, the quotient $\mathcal{E}_j(\dd)/C_{{\m}jj}$ is the classical coefficient of determination of model pixel $j$, and its square root is the $\btheta$-multiple correlation coefficient \cite[][\S6.5.2.]{mardia1979} \cite[cf.][\S4.4]{anderson2003}.

\section{Bayesian interpretation of conditional normalizing flow training}\label{app:cnf-bayes}

Following \citet{papamakarios2016fast}, the derivation below shows that a cNF
trained by conditional maximum likelihood recovers the Bayesian posterior
under the assumptions stated below.

Assume training pairs are drawn from the joint distribution $p(\m,\dd)$ induced
by the geological prior and observation law in Section~\ref{sec:inverse-problem}.
For the following density-based derivation, assume that the target conditional
densities exist, that $p_{\btheta}(\m\mid\dd)>0$ wherever
$p(\m\mid\dd)>0$, and that the log-density expectations below are finite.

The Kullback--Leibler (KL) divergence from the target posterior to the learned
conditional density is
\begin{equation}\label{eq:app-cnf-kl}
    D_{\mathrm{KL}}\!\left(p(\m\mid\dd)\,\|\,
                           p_{\btheta}(\m\mid\dd)\right)
    =\int p(\m\mid\dd)
       \log\frac{p(\m\mid\dd)}{p_{\btheta}(\m\mid\dd)}\,\mathrm{d}\m.
\end{equation}
Expanding the logarithm and averaging over observations, with
$p(\m,\dd)=p(\dd)\,p(\m\mid\dd)$, gives
\begin{equation}\label{eq:app-cnf-loss-kl}
\begin{aligned}
    &\E_{p(\dd)}\!\left[
        D_{\mathrm{KL}}\!\left(p(\m\mid\dd)\,\|\,
                               p_{\btheta}(\m\mid\dd)\right)\right]\\
    &\qquad=\E_{p(\m,\dd)}[\log p(\m\mid\dd)]
             -\E_{p(\m,\dd)}[\log p_{\btheta}(\m\mid\dd)]\\
    &\qquad=-H_p(\m\mid\dd)+\mathcal{L}_{\mathrm{pop}}(\btheta).
\end{aligned}
\end{equation}
Here $H_p(\m\mid\dd)=-\E_{p(\m,\dd)}[\log p(\m\mid\dd)]$ is the
conditional differential entropy of the target distribution, and the
population negative log-likelihood is
\begin{equation}\label{eq:app-cnf-population}
    \mathcal{L}_{\mathrm{pop}}(\btheta)
    =-\E_{p(\m,\dd)}\!\left[\log p_{\btheta}(\m\mid\dd)\right].
\end{equation}
The entropy term is independent of $\btheta$. Minimizing the posterior KL
divergence averaged over observations is therefore equivalent to minimizing
$\mathcal{L}_{\mathrm{pop}}(\btheta)$: the two objectives have the same
minimizers.

Because KL divergence is non-negative and vanishes only when its two
distributions are equal, a cNF family that can represent the target posterior
recovers $p_{\btheta^\star}(\m\mid\dd)=p(\m\mid\dd)$ at a global minimum
$\btheta^\star$ of the population loss (\ref{eq:app-cnf-population}). This equality holds for
$p(\dd)$-almost every observation and almost everywhere in velocity space.

Equation~\ref{eq:cnf-nll} is the finite-sample estimate of this population
loss. For independent pairs drawn from $p(\m,\dd)$ and any fixed $\btheta$
with an integrable log density, the law of large numbers gives
$\mathcal{L}_{\mathrm{NLL}}(\btheta)\to
\mathcal{L}_{\mathrm{pop}}(\btheta)$ almost surely as $N\to\infty$.

Note that pointwise convergence of the loss for fixed $\btheta$
alone does not establish posterior recovery by a fitted
network.

\par
\endgroup

\end{document}